\documentclass[%
 reprint,
superscriptaddress,
twocolumn, amsmath,amssymb,aps,pre]{revtex4-2}

\usepackage{amssymb,amsmath,bm}
\usepackage{enumerate}
\usepackage[utf8]{inputenc}
\usepackage{cancel}
\usepackage{color}
\usepackage[colorlinks,linkcolor=blue,urlcolor=blue,citecolor=blue]{hyperref}
\usepackage{float}
\usepackage{xr}
\usepackage[toc]{appendix}
\usepackage{graphicx,epstopdf}
\usepackage{tikz}
\usepackage{comment}

\usepackage{mathabx}

\def\be{\begin{equation}}
\def\ee{\end{equation}}
\def\bea{\begin{eqnarray}}
\def\eea{\end{eqnarray}}

\begin{document}

\preprint{APS/123-QED}

\title{Ising dynamics under gamma-distributed resetting times}

 \author{Trifce Sandev}
  \email{trifce.sandev@manu.edu.mk}
 \affiliation{Research Center for Computer Science and Information Technologies, Macedonian Academy of Sciences and Arts, Bul. Krste Misirkov 2, 1000 Skopje, Macedonia}
 \affiliation{Institute of Physics, Faculty of Natural Sciences and Mathematics, Ss.~Cyril and Methodius University, Arhimedova 3, 1000 Skopje, Macedonia}
 \affiliation{Department of Physics, Korea University, Seoul 02841, Republic of Korea}%

\author{Suvam Pal}

\email{suvamjoy256@gmail.com}
\affiliation{Physics and Applied Mathematics Unit, Indian Statistical Institute, 203 B.T. Road, Kolkata, India}%

\author{Arnab Pal}%
\email{arnabpal@imsc.res.in}
\affiliation{The Institute of Mathematical Sciences, CIT Campus, Taramani,
Chennai 600113, India}
\affiliation{Homi Bhabha National Institute, Training School Complex, Anushakti Nagar, Mumbai, Maharashtra 400094, India}%

 \author{Dragi Karevski}
  \email{dragi.karevski@univ-lorraine.fr}
  \affiliation{Laboratoire de Physique et Chimie Th\'eoriques, Universit\'e de Lorraine, CNRS, F-54000 Nancy, France}

\date{\today}

\begin{abstract}
We investigate the non-equilibrium dynamics and stationary properties of the one- and two-dimensional nearest-neighbor Ising models evolving under Glauber dynamics subject to stochastic resetting with gamma-distributed inter-reset times. By analytically solving the renewal equations in Laplace space and corroborating our results with extensive Monte Carlo simulations, we obtain exact closed-form expressions for the time-dependent and stationary magnetization probability densities and mean magnetizations across all temperature regimes. In contrast to exponential and power-law resetting protocols, tuning the gamma shape parameter $\alpha$ and resetting rate $r$ reveals a richer phase structure in the $(r, \alpha)$ plane. In one dimension, as well as in the two-dimensional paramagnetic phase ($T > T_c$), we uncover four distinct stationary regimes: a standard paramagnetic phase, a resetting-induced pseudoferromagnetic phase, a quasiferromagnetic phase ($0 < \alpha < 1$, $r < r^\ast(T)$) exhibiting a divergent peak at zero magnetization alongside a strictly finite peak at the reset magnetization $m_0$, and a unimodal interior-peaked phase ($\alpha > 1$, $r > r^\ast(T)$) whose peak shifts continuously toward smaller magnetization as $\alpha$ increases. Below and at the critical temperature in two dimensions ($T \le T_c$), gamma resetting modifies the boundary asymptotics and generates a tunable, $\alpha$-dependent critical scaling prefactor while preserving a stationary state for all $\alpha > 0$. Finally, we demonstrate that our framework continuously bridges Markovian exponential resetting ($\alpha = 1$) and deterministic sharp resetting in the large-$\alpha$ limit ($\alpha \to \infty$). Our results are corroborated with extensive Monte Carlo simulations.
\end{abstract}

\maketitle

\section{Introduction}

Stochastic resetting has emerged as a versatile mechanism for controlling non-equilibrium dynamics in a broad class of stochastic systems. In this process, a system undergoing its natural dynamics is intermittently returned to a prescribed initial state or configuration, from which its evolution resumes. The competition between the underlying dynamics and the resetting events can profoundly alter the relaxation properties and long-time behavior of the system. In particular, resetting generally breaks detailed balance and can drive the system into a non-equilibrium steady state (NESS), characterized by a stationary probability distribution maintained by persistent probability currents~\cite{evans2011diffusion,evans2011diffusionopt,evans2013optimal,pal2015diffusion,pal2016diffusion,eule2016non}. The resulting stationary states can exhibit non-trivial spatial and temporal structures, with their properties tunable through the parameters defining the resetting protocol. Beyond the modification of stationary-state properties, resetting also provides a framework for controlling relaxation processes and manipulating the approach towards steady states. These aspects have motivated investigations of the thermodynamic cost of resetting~\cite{fuchs2016stochastic,pal2017integral,gupta2020work,mori2023entropy}. Furthermore, extending the resetting protocol beyond the conventional Poissonian prescription, by considering different statistics of the inter-reset intervals, introduces additional control over the transient and stationary properties of non-equilibrium systems~\cite{evans2020stochastic,pal2016diffusion,gupta2016resetting,nagar2016diffusion,eule2016non,mendez2016characterization}.

The framework of stochastic resetting has subsequently been extended to a wide variety of physical systems and dynamical processes, going well beyond conventional Brownian diffusion. These include diffusion in external potentials~\cite{pal2015diffusion,maso2019transport,ray2020diffusion,singh2020resetting}, heterogeneous diffusion processes with spatially varying diffusivity~\cite{lenzi2022transient,sandev2022heterogeneous,santra2022effect}, and anomalous transport processes~\cite{bodrova2020continuous,wang2022restoring,mendez2022nonstandard,biswas2025resetting,trajanovski2025generalized,pal2026resetting}. Particularly interesting developments have emerged in interacting many-particle systems, where resetting can generate non-trivial stationary correlations and substantially modify collective fluctuations. Examples include current fluctuations and large-deviation phenomena in resetting particle systems~\cite{basu2019symmetric,sarkar2022synchronization}, as well as the emergence of NESS in interacting particle ensembles such as Dyson and ordinary Brownian gas~\cite{biroli2025resetting,biroli2026first}, Kuramoto model \cite{sarkar2022synchronization,majumder2024kuramoto} and fluctuating interfaces \cite{gupta2014fluctuating,gupta2016resetting}. Related ideas have also been developed in quantum many-body systems, where stochastic resetting provides a means of engineering NESS and modifying the signatures of quantum phase transitions~\cite{perfetto2021designing,yin2025restart,roy2025quantum}. In parallel with these theoretical developments, resetting protocols have been realized experimentally using optical traps, enabling the investigation of non-equilibrium relaxation and stationary-state formation ~\cite{tal2020experimental,besga2020optimal,faisant2021optimal,goerlich2023experimental,kundu2026emulating,goerlich2026time}, and have also been implemented using mechanical robots~\cite{paramanick2024uncovering,paramanick2024programming}. For broader perspectives on the development and emerging directions of the field, we refer the reader to existing reviews~\cite{evans2020stochastic,pal2022inspection,gupta2022stochastic,pal2024random,nagar2023stochastic}.

\begin{figure*}
    \centering
    \includegraphics[width=\linewidth]{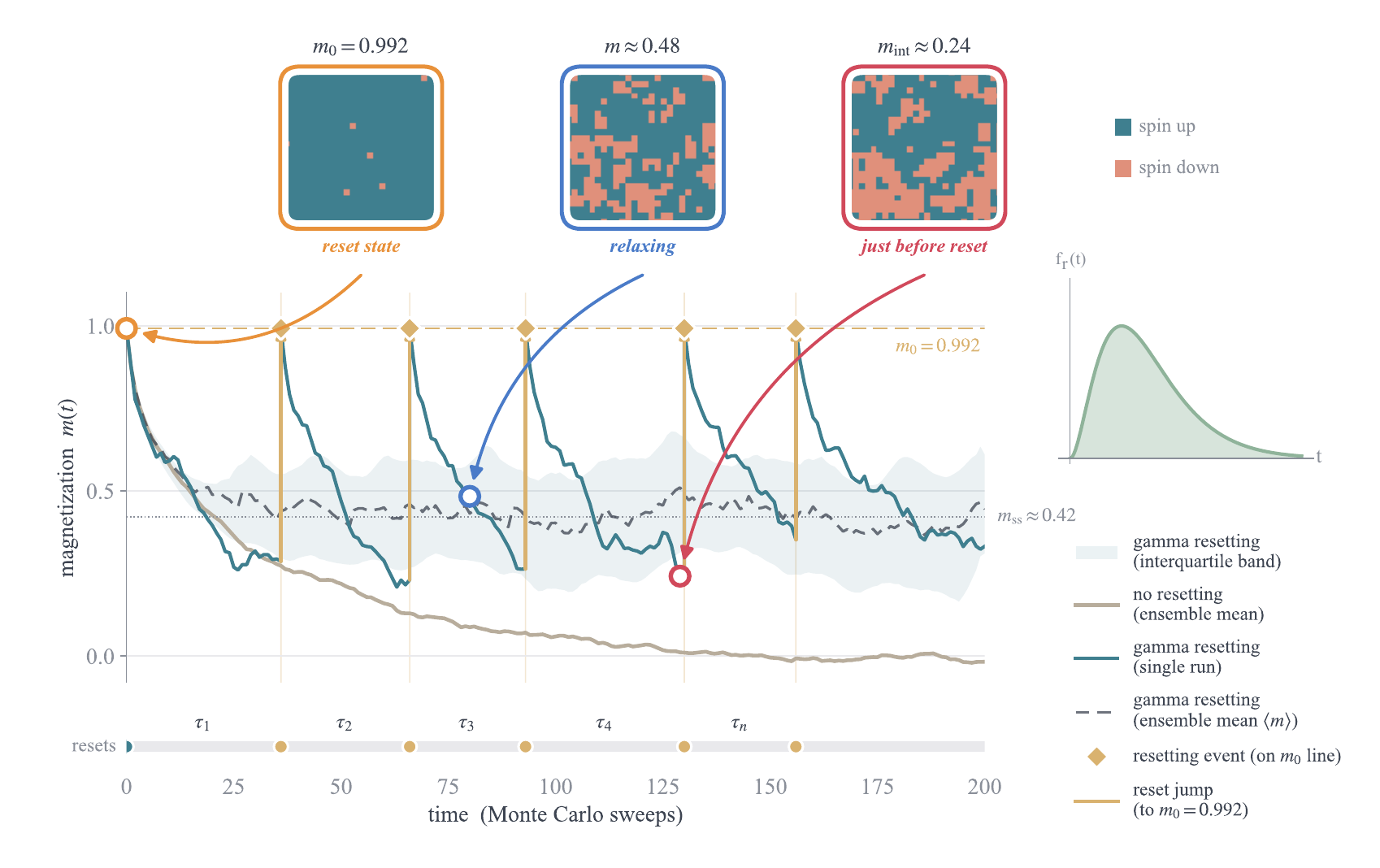}
    \caption{Ising dynamics under gamma resetting. (Main panel) Magnetization $m(t)$ of a two-dimensional Ising model ($L=64$, periodic boundaries) evolving under heat-bath Glauber dynamics at $T=2.6>T_c$, with time measured in Monte Carlo sweeps (MCS). The system is prepared in, and repeatedly reset to, a nearly
    ordered configuration with $m_0=0.992$ (dashed gold line). Resetting events (gold diamonds and arrows) occur after random intervals $\tau_1,\tau_2,\dots,\tau_n$ (bottom strip) drawn from the gamma distribution with $\alpha=3$ and $r=0.075$. The solid teal curve shows a single realization; the dashed curve and shaded band show the ensemble mean and interquartile range over 60 realizations; and the grey curve shows the ensemble mean without resetting, which decays to zero. Under resetting, $m(t)$ approaches a nonequilibrium steady state with $m_{\rm ss}\approx0.42$ (dotted line). (Top) Portions of the spin configuration ($26\times26$ sites) at the marked times: the reset state ($t=0$, orange), a relaxing state ($t=80$, $m\approx0.48$, blue), and the state just before a reset ($t=129$, $m_{\rm int}\approx0.24$, red).}
    \label{dynamics}
\end{figure*}

Quite interestingly, stochastic resetting has been established as an effective mechanism for engineering desired NESS by tuning the resetting parameters in the classical Ising model, first shown by Magoni \textit{et al} \cite{magoni2019ising,magoni2020ising} and later extended \cite{nagar2023stochastic,chen2024crossover,vk2026ising,vk2026stochastic}. Magoni \textit{et al} studied the nearest-neighbor Ising model evolving under Glauber dynamics with exponential resetting \cite{magoni2020ising}, where the system is intermittently returned to an initial configuration with magnetization $m_0$ at a constant rate. For both one- and two-dimensional lattices, it was shown that resetting induces a novel ``pseudoferro'' phase above the critical temperature, characterized by a gapless stationary magnetization distribution that vanishes as a power law for $m \to 0$~\cite{magoni2020ising}. Extending this constant-rate protocol to critical dynamics in two dimensions, Chen and Zhong~\cite{chen2024crossover} demonstrated that resetting drives a finite-size crossover from anomalous subdiffusion to normal diffusion of the order parameter while reshaping the magnetization distribution from double-peaked to single-peaked. More recently, the interplay between resetting statistics and collective ordering has been explored under heavy-tailed, power-law inter-reset time distributions in both nearest-neighbor~\cite{vk2026ising} and infinite-range mean-field~\cite{vk2026stochastic} Ising models by Anagha and Nagar. These studies revealed that power-law resetting generates qualitatively distinct non-equilibrium phases, including nonstationary regimes, a double-peaked ``quasiferro'' state above criticality (with divergences at $m=0$ and $m=m_0$), and a crossover between single-peaked and double-peaked ferromagnetic states below criticality in two dimensions~\cite{vk2026ising,vk2026stochastic}. Motivated by the sensitivity of these collective phases to the underlying waiting-time distribution, in the present paper we investigate the one- and two-dimensional Ising models under gamma-distributed resetting (see Fig \ref{dynamics}), which continuously interpolates between bursty small-interval behavior ($0 < \alpha < 1$) and regular, sharp resetting ($\alpha \to \infty$), and derive exact analytical results for the time-dependent and stationary magnetization densities and mean magnetizations, corroborated by Monte Carlo simulations.

Our analysis reveals several key results that highlight the decisive role of temporal resetting statistics in shaping magnetic order. First, unlike heavy-tailed power-law resetting where stationarity breaks down for small tail exponents, gamma-distributed resetting always drives the Ising system into a nonequilibrium stationary state for all $\alpha > 0$ and $r > 0$. Second, in both the one-dimensional Ising model and the high-temperature paramagnetic phase ($T > T_c$) of the two-dimensional lattice, tuning the shape parameter $\alpha$ and rate $r$ partitions the phase diagram into four distinct regimes: a conventional paramagnetic state ($r < r^*(T)$, $\alpha \ge 1$) [where $r^\ast(T)$ is relaxation rate of the magnetization in the absence of resetting], a non-divergent quasiferromagnetic state ($r < r^\ast(T)$, $0 < \alpha < 1$) exhibiting peaks at both $m = 0$ and $m = m_0$ separated by an interior minimum, a monotonic pseudoferromagnetic phase ($r > r^\ast(T)$, $0 < \alpha < 1$), and a unimodal phase ($r > r^\ast(T)$, $\alpha > 1$) characterized by an interior peak that shifts continuously toward smaller magnetization as $\alpha$ increases. Third, for the one-dimensional Ising model, we obtain exact closed-form expressions for the time-dependent magnetization density and mean magnetization in terms of two- and three-parameter Mittag-Leffler functions, as well as exact algebraic expressions for the stationary density (via incomplete gamma functions) and stationary mean magnetization across all $\alpha$ and $r$. Fourth, extending the renewal framework to the two-dimensional ferromagnetic ($T < T_c$) and critical ($T = T_c$) regimes, we derive exact stationary magnetization densities, Fox $H$-function representations for the ordered-phase mean magnetization, and $\alpha$-modulated critical scaling laws. Finally, we demonstrate across both one and two dimensions that while $\alpha = 1$ recovers standard Poissonian resetting, taking the large-$\alpha$ limit ($\alpha \gg 1$) causes both the stationary magnetization distribution and mean magnetization to converge asymptotically to those of a deterministic sharp resetting protocol with period $t^* = (\alpha - 1)/r$, with all analytical predictions corroborated by extensive Monte Carlo simulations.

The paper is outlined as follows. In Sec.~\ref{sec2}, we provide the general structure of a stochastic process with intermittent restarts. Here, we discuss 
the canonical behavior of such processes by considering the resetting distribution to be gamma-distributed and sharp-resetting. The effect of gamma-distributed resetting on the 1D Ising model has been analyzed in Sec.~\ref{sec3}. In Sec.~\ref{sec4}, we provide a complete analysis of the 2D Ising model under gamma-distributed resetting. Finally, in Sec.~\ref{sec5}, we conclude the work, alongside the future direction.

\section{Gamma-distributed and sharp resetting}\label{sec2}

We start by defining the probability density function (PDF) $P_r(x,t)$ in the presence of intermediate restarts. Applying the renewal structure~\cite{maso2019transport,evans2020stochastic,pal2016diffusion}, we can write
\begin{align}\label{renew_eq}
    P_r(x,t)=R(t)P(x,t)+\int_{0}^{t}f_r(\tau)P_r(x,t-\tau)\,d\tau,
\end{align}
where $P(x,t)$ is the propagator for the underlying process in the absence of resetting, $f_r(t)$ is the normalized density of resetting time and $R(t)=\int_{t}^{\infty}f_r(\tau)\,d\tau$ is the probability that no resetting has occurred upto time $t$. Notably, the first term on the right-hand side of Eq.~\eqref{renew_eq} indicates temporal evolution in the absence of resetting. The second term on the right-hand side in Eq.~\eqref{renew_eq} represents multiple resetting events until time $t$. In the Laplace domain (the Laplace transform of the function $f(t)$ is defined by $\hat{f}(s)=\mathcal{L}[f(t)]=\int_{0}^{\infty}e^{-st}f(t)\,dt$), the relation between those is $\hat{R}(s)=[1-\hat{f}_r(s)]/s$. In Laplace domain, from Eq.~\eqref{renew_eq}, one finds
\begin{equation}
    \hat{P}_r(x,s)=\frac{\mathcal{L}\left[R(t)P(t)\right]}{1-\hat{f}_r(s)}
\end{equation}
which can be further simplified to 
\begin{equation}\label{p-cap}
    \hat{P}_r(x,s)=\frac{\mathcal{L}\left[R(t)P(t)\right]}{s\hat{R}(s)}.
\end{equation}
Furthermore, by applying the initial value theorem~\cite{maso2019transport,evans2020stochastic}, the large-time behavior of $P_r(x,t)$ can be captured in the following way
\begin{equation}\label{def-long-time}
    \lim_{t\rightarrow\infty}P_r(t)=\lim_{s\rightarrow0}s\hat{P}_r(s).
\end{equation}
Essentially, Eq.~\eqref{def-long-time} reduces to the following expression for non-equilibrium stationary state (NESS)
\begin{equation}\label{stationary_solution}
    P_r^{st}=\lim_{t\rightarrow\infty}P_r(t)=\frac{\int_{0}^{\infty}R(t)P(t)\,dt}{\int_{0}^{\infty}R(t)\,dt},
\end{equation}
where $\lim_{s\rightarrow0}\hat{R}(s)=\left.\mathcal{L}\left[R(t)\right]\right|_{s=0}=\int_{0}^{\infty}R(t)\,dt$. Notably, Eq.~\eqref{stationary_solution} puts a bound on resetting probability $f_r(t)$ \textit{i.e.,} $\int_{0}^{\infty}f_r(t)\,dt<\infty$. Essentially, this indicates that the dynamics converges to a NESS if $f_r(t)$ decays faster than $1/t^2$; otherwise, the system deviates from the NESS.

Over the years, research has been devoted to different resetting mechanisms. The most used is the exponential (Poissonian) resetting, $f_r(t)=re^{-rt}$, where $r>0$ is the resetting rate, and $R(\tau)=e^{-r\tau}$~\cite{evans2020stochastic}. Another resetting mechanism is of power-law type,
$f_r(t)=\alpha\tau_0^{-1}(1+t/\tau_0)^{-(\alpha+1)} \simeq\alpha\tau_0^{\alpha}t^{-(\alpha+1)}$, where $t\in[\tau_0,\infty)$, and $\alpha>0$. For this case, $R(t)=(1+t/\tau_0)^{-\alpha}\simeq(\tau_0/t)^{\alpha}$.
Thus, $\int_{0}^{\infty}R(t)\,dt=\tau_0/(\alpha-1)$ for $\alpha>1$, which means that the system will reach a NESS only for $\alpha>1$~\cite{evans2020stochastic}.

Here, we consider gamma resetting~\cite{eule2016non,radice2022diffusion} which is parameterized by shape $\alpha>0$ and a scale, denoted by $1/r$, namely
\begin{align}\label{def-gamma-t}
    f_r(t)=\dfrac{r^\alpha t^{\alpha-1}}{\Gamma(\alpha)}e^{-rt}, 
\end{align}
with $r>0$. In terms of the shape and scale parameters, the mean and variance are $\langle T\rangle_f=\alpha/r$ and $\sigma^2_f=\langle T\rangle_f^2/\alpha$, respectively. Moreover, with $\alpha>1$, there is a maximum of the gamma distribution located at $t^\ast=(\alpha-1)/r$. In the Laplace domain, Eq.~\eqref{def-gamma-t} can be expressed in the following way
\begin{equation}\label{def-gamma-lap}
    \hat{f}_r(s)=r^\alpha(s+r)^{-\alpha},
\end{equation}
with
\begin{equation}\label{def-cumul-gamma}
    R(t)=\frac{\Gamma(\alpha,rt)}{\Gamma(\alpha)},
\end{equation}
where $\Gamma(\alpha,rt)$ is the upper incomplete gamma function, $\Gamma(\alpha,rt)=\int_{rt}^\infty\tau^{\alpha-1}e^{-\tau}\,d\tau$. In the Laplace domain, Eq.~\eqref{def-cumul-gamma} reads
\begin{align}\label{Lap-cum-r}
    \mathcal{L}[R(t)]=\frac{1}{s}\frac{(s+r)^\alpha-r^\alpha}{(s+r)^\alpha}.
\end{align}
Note that, by putting $\alpha=1$ in Eq.~\eqref{def-gamma-t} reduces to the exponential distribution \textit{i.e.,} $re^{-rt}$. Moreover, in terms of the mean and variance, Eq.~\eqref{def-gamma-lap} can be rewritten as
\begin{equation}\label{def-gamma-lap-2}
    \hat{f}_r(s)=\left(1+\dfrac{s\langle T\rangle_f}{\alpha}\right)^{-\alpha}.
\end{equation}
In order to compare sharp resetting with gamma resetting, we analyze Eq.~\eqref{def-gamma-lap-2} in the limit $r\to \infty$ and $\alpha\to \infty$ simultaneously, keeping their ratio fixed at $\alpha/r=t_0$, which essentially indicates $\langle T\rangle_f=t_0$ and $\sigma^2_f\to 0$. In large $\alpha$ limit, from Eq.~\eqref{def-gamma-lap-2} reduces to
\begin{equation}
    \hat{f}_r(s) = e^{-st_0}.
\end{equation}
By performing the inverse Laplace transform, from the above identity we get
\begin{equation}
    f_r(t)=\delta(t-t_0).
\end{equation}
The survival probability is thus simply given by $R(t)= \theta(t_0-t)$ for $t>0$, where $\theta(u)$ is the Heaviside step function (vanishing for negative arguments and equal to one for positive arguments). In this context, we derive the NESS and mean magnetization of the 1D Ising model for gamma-distributed and sharp resetting scenarios in the next section.

\section{1D Ising model under resetting}\label{sec3}

Here, we start with a brief outline of the Ising model and other key quantities. The Hamiltonian of the nearest-neighbor Ising
model with $N$ sites and periodic boundary conditions is given by~\cite{chandler1987introduction}
\begin{align}
    H=-J\sum_{\langle ij\rangle}s_is_j,
\end{align}
where $J$ is the coupling strength, and spin value at each site $i$ can be $s_{i}=\pm1$, and the summation $\langle ij\rangle$ is over all nearest neighbors. The initial state is characterized by initial magnetization $m_0$ of the system. The spins are independently chosen to have value $\pm1$ with probability $(1 \pm m_0)/2$, where $m_0 \in [0, 1]$, and the individual spins flip
according to the Glauber rate. The magnetization at any instant $t$ is defined as $\mu(t)=\sum_{i}s_i(t)/N$. Moreover, at time $t$, we get the average magnetization $m(t)=\langle \mu(t)\rangle_P$, where $\langle\cdots\rangle_P$ denotes the ensemble average. Importantly, in the large time limit we get two different phases depending on the temperature: (i) \textit{ferromagnetic phase} (with $T<T_c$): here $m(t)$ converges to $m_{eq}~(> 0)$, and (ii) \textit{paramagnetic phase} (with $T>T_c$): $m(t)$ decays to $0$, irrespective of the initial configuration. In the 1D Ising model, since the critical temperature $T_c=0$, only the paramagnetic phase is observed.

\begin{figure*}
    \centering
    \scalebox{1.0}{\includegraphics[width=\linewidth]{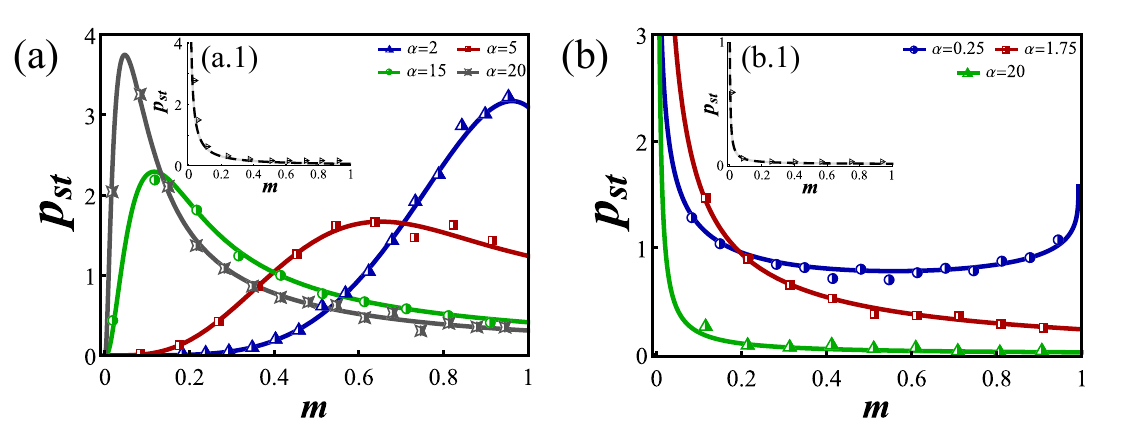}}
    \caption{Panel (a) illustrates the variation of the stationary state with different $\alpha$ as indicated in Eq.~\eqref{ness_1D}. Here, by considering $m_0=0.992,~r=3~(>r^*(T))$ and $r^*(T)=0.4836$, we illustrate the qualitative behavior of the stationary state with different values of $\alpha=2,~5,~15,~20$, which are represented in blue, green, and red colors, respectively. Solid lines describe the theoretical analysis as discussed in Eq.~\eqref{ness_1D}, and the markers indicate the simulated results. By considering $\alpha=100$, we observe a good agreement between Eqs.~\eqref{ness_1D} (indicated with markers) and \eqref{pst-delta} (in dashed line), as described in the inset (a.1). Similarly, in panel (b) we illustrate the behavior of the Eq.~\eqref{ness_1D} with $r=0.2~(<r^*(T))$ with different $\alpha=0.25,~1.75,~20$.}
    \label{fig-ness-mag-1d}
\end{figure*}

\subsection{General expressions under arbitrary resetting}

To capture the qualitative behavior of the resetting-mediated dynamics of 1D Ising model, we need to determine the PDF of the underlying process $P_0(m,t)$. At a particular instant $t$, the PDF can be expressed as $P_0(m,t)=\delta(m-m(t))$. Additionally, the underlying magnetization follows Glauber dynamics~\cite{glauber1963time}, which can be determined in the following way
\begin{equation}\label{1D-glauber}
    m(t)=m_0\,e^{-(1-\gamma)t},
\end{equation}
where $\gamma=1-\text{tanh}\left(\frac{2J}{k_BT}\right)$. Furthermore, $1-\gamma$ can be quantified with $r^\ast(T)$, which describes the relaxation rate of the underlying dynamics. It increases monotonically with temperature, from $r^\ast\to 0$ as $T\to 0$ (where relaxation becomes infinitely slow, reflecting $T_c=0$ in one dimension) to $r^\ast\to 1$ as $T\to\infty$ (where spins flip independently). For instance, for $J=k_B=1$ and $T=3.5$ one has $r^\ast(T)\simeq 0.4836$, the value used in our numerical illustrations. Essentially, $r^\ast(T)$ is the natural scale against which the resetting rate $r$ should be compared, because the stationary statistics depend on $r$ and $T$ only through the ratio $r/r^\ast(T)$. When $r < r^\ast(T)$, the system relaxes faster than it is reset and builds up weight near $m = 0$. When $r > r^\ast(T)$, resetting dominates and the stationary density vanishes at $m = 0$. $r^\ast(T)$ therefore acts as a critical resetting rate that separates the different stationary phases discussed in this section.

In the presence of general resetting, the magnetization density can be obtained from the renewal equation (see Eq.~\eqref{renew_eq})
\begin{align}\label{1D-renew-p}
    P_r(m,t)=R(t)&\delta(m-m(t))\nonumber\\
    &+\int_{0}^{t}f_r(\tau)P_r(m,t-\tau)\,d\tau.
\end{align}
In the Laplace domain, the PDF (see Eq.~\eqref{p-cap}) 
\begin{equation}
    \hat{P}_r(m,s)=\frac{1}{s\hat{R}(s)}\mathcal{L}\left[R(t)\delta(m-m(t))\right].
\end{equation}
In the large-time limit, $P_r(m,t)$ converges to a NESS, which can be expressed by using Eq.~\eqref{stationary_solution}, which reads
\begin{equation}\label{def-ness-1D}
    P_r^{st}(m)=\frac{1}{\int_{0}^{\infty}R(t)\,dt}\int_{0}^{\infty}R(t)\delta(m-m(t))\,dt.
\end{equation}
Moreover, by defining the mean magnetization as
\begin{equation}
    \langle m(t)\rangle_r =\int_{0}^{\infty}mP_r(m,t)\,dm,
\end{equation}
which can be further simplified by using the renewal structure of the PDF (see Eq.~\eqref{1D-renew-p}) in the following way
\begin{align}\label{mag-def}
    \langle m(t)\rangle_r=&R(t)\int_{0}^{\infty}m\delta(m-m(t))\,dm\nonumber\\&+\int_{0}^{t}f_r(\tau)\left[\int_{0}^{\infty}mP_r(m,t-\tau)\,dm\right]d\tau.
\end{align}
By performing Laplace transform on the above identity, we arrive at
\begin{align}\label{mm_lap_def}
    \langle \hat{m}(s)\rangle_r=\frac{1}{s\hat{R}(s)}\mathcal{L}\left[R(t)m(t)\right].
\end{align}
In the large-time limit, it approaches a stationary value
\begin{align}\label{mag-def-st}
    \langle m\rangle_{r}=\frac{1}{\int_{0}^{\infty}R(t)\,dt}\int_{0}^{\infty}R(t)m(t)\,dt.
\end{align}

In the next section, we present the key analysis of this paper, considering a gamma-distributed resetting time.

\subsection{Magnetization density}

Here, we start by considering $f_r(t)$ to be gamma-distributed resetting, as indicated in Eq.~\eqref{def-gamma-t}. Utilizing Eqs.~\eqref{def-gamma-t} and \eqref{1D-renew-p}, one can find the magnetization density, which reads
\begin{align}\label{density_1D}
    P_r(m,t)
    =&\frac{\Gamma\left(\alpha,r t'\right)}{\Gamma(\alpha)r^\ast(T)m}\Big[\delta\left(t-t'\right)\nonumber\\&+r^\alpha e^{-r(t-t')}(t-t')^{\alpha-1}E_{\alpha,\alpha}\left(r^\alpha(t-t')^\alpha\right)\Big],
\end{align}
for $m\in[0,m_0]$, where $t'=\log{(m_0/m)}/r^\ast(T)$, $r^\ast(T)=1-\gamma=\text{tanh}\left(2J/[k_BT]\right)$, and $E_{\alpha,\beta}(z)$ is the two-parameter Mittag-Leffler function as indicated in Eq.~(\ref{two parameter ML}). For brevity, we provide the derivation of Eq.~\eqref{density_1D} in Appendix~\ref{appA}.

\begin{figure}
    \centering
    \includegraphics[width=\linewidth]{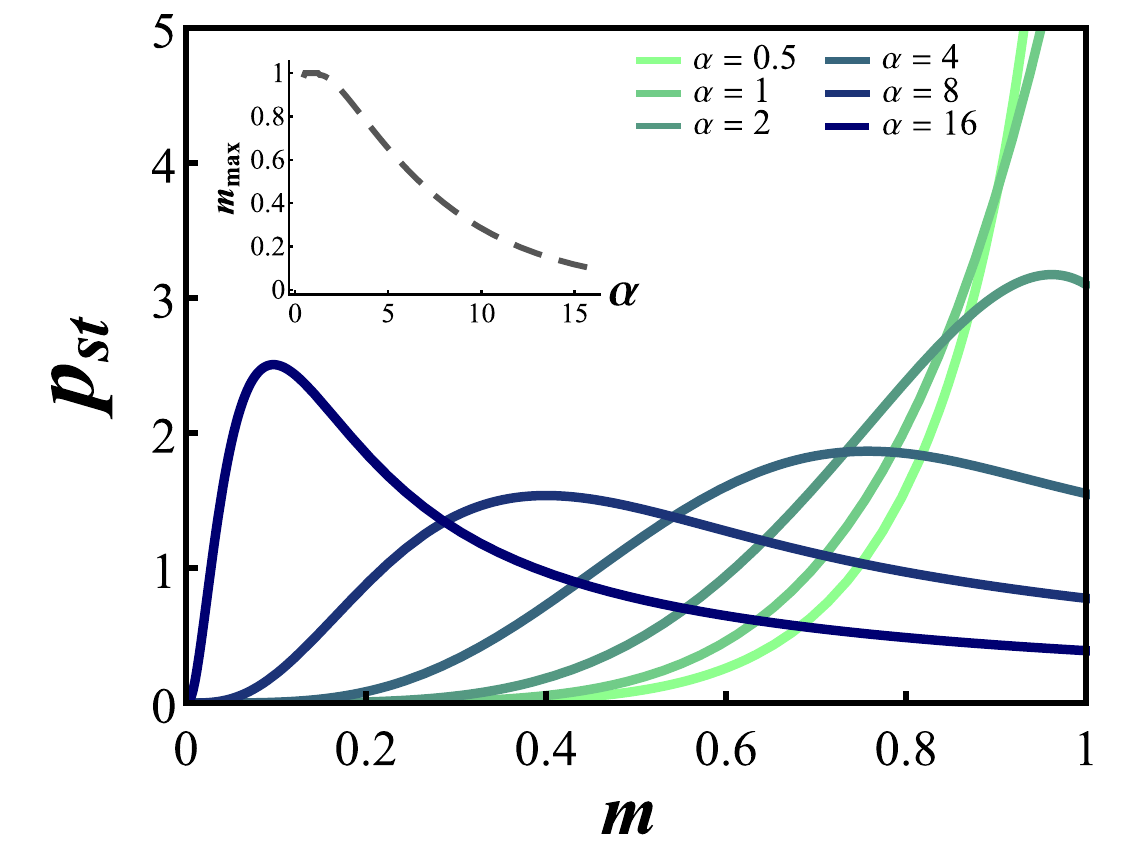}
    \caption{Variation of the $p_{st}$ with $\alpha$ (see Eq.~\eqref{ness_1D}) while other parameters are fixed at $m_0=0.992,~r=3$ and $r^*(T)=0.4836$. The inset figure illustrates how the position of the maximum varies with $\alpha$.}
    \label{fig-ness-1d-vary-alpha}
\end{figure}

In the large-time limit, the magnetization PDF converges to NESS, which can be expressed by using asymptotic behavior of the Mittag-Leffler function (see Eq.~\eqref{ml_asumpt_plus})
\begin{align}\label{ness_1D}
    P_r^{st}(m)=\frac{r}{mr^\ast(T)}\frac{\Gamma\left(\alpha,r/r^\ast(T)\log\left(m_0/m\right)\right)}{\Gamma(1+\alpha)}.
\end{align}
In the vicinity $m\to 0$, from Eq.~\eqref{ness_1D}, we get
\begin{align}
    P_r^{st}(m)\sim&\frac{\left(r/r^\ast(T)\right)^\alpha}{\Gamma(1+\alpha)m_0}\nonumber\\&\times \left(m_0/m\right)^{1-r/r^\ast(T)}\log^{\alpha-1}\left(m_0/m\right).
\end{align}
Essentially, the above identity either diverges as a power-law with logarithmic correction if $r<r^\ast(T)$ or goes to zero if $r>r^\ast(T)$. Moreover, close to $m_0$ \textit{i.e.,} initial magnetization, Eq.~\eqref{ness_1D} behaves as
\begin{align}
    P_r^{st}(m)\sim &\frac{r(m_0/m)}{\alpha m_0r^\ast(T)}\nonumber\\
    &\times\left\{1-\frac{[r/r^\ast(T)]^\alpha}{\Gamma(1+\alpha)}\log^\alpha\left(m_0/m\right)\right\}.
\end{align}
In this domain, it approaches a constant value $P_{r}^{st}(m)=r/[\alpha m_0 r^\ast(T)]$. We provide the graphical representation of the NESS (see Eq.~\eqref{ness_1D}) in Fig.~\ref{fig-ness-mag-1d}. In Fig.~\ref{fig-ness-mag-1d}(a) and \ref{fig-ness-1d-vary-alpha}, we observe that with $r>r^\ast(T)$ and $0<\alpha<1$ the density grows monotonically; i.e., we observe a pseudoferro phase as for the case in the presence of exponential resetting~\cite{magoni2020ising}. For $r>r^\ast(T)$ and $\alpha>1$, the density goes to zero for $m=0$, has a maximum that moves to smaller values of $m$ as $\alpha$ increases, and then decreases as $m$ approaches $m_0$. Therefore, the magnetization density exhibits different behaviors compared with exponential and power-law resetting. The behavior of the magnetization density with $\alpha$, as well as the behavior of the maximum magnetization density with $\alpha$, are shown in Fig.~\ref{fig-ness-1d-vary-alpha}.

On contrary, with $r<r^\ast(T)$, $\alpha\geq 1$ we observe paramagnetic phase; the NESS decays monotonically with $m$, as it observed in 1D Ising model with exponential resetting~\cite{magoni2020ising}. However, 
with $r<r^\ast(T)$ and $0<\alpha<1$ we observe a non-trivial behavior of NESS with $m$, as illustrated in Fig.~\ref{fig-ness-mag-1d}(b). Here, we observe a minimum at $m^\ast$, which can be obtained from $\left.\frac{\partial}{\partial m}P_{r}^{st}(m)\right|_{m=m^\ast}=0$, i.e.,
\begin{align}\label{extremum}
    &\left(r/r^\ast(T)\right)^\alpha\left(m_0/m^\ast\right)^{-r/r^\ast(T)}\log^{\alpha-1}\left(m_0/m^\ast\right)\nonumber\\&=\Gamma\left(\alpha,r/r^\ast(T)\,\log\left(m_0/m^\ast\right)\right),
\end{align}
and two peaks: diverging one at $m=0$ and finite one at $m=m_0$. This is a quasiferro phase. The divergence at $m=0$ represents paramagnetic tendency, while the finite peak at $m=m_0$ represents the resetting-induced order. This behavior is similar to that observed in the 1D Ising model under power-law resetting, except that the peak at $m=m_0$ also diverges~\cite{vk2026ising}.

\subsection{Mean magnetization}

\begin{figure}
    \centering
    \includegraphics[width=\linewidth]{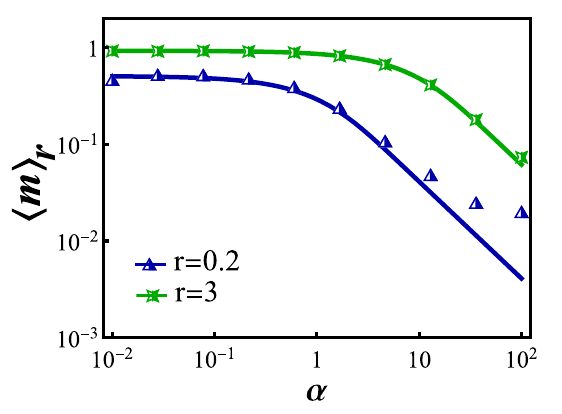}
    \caption{In this figure, we demonstrate the variation of the mean magnetization $\langle m\rangle_{r}$ with $\alpha$ for $r=0.2$ and $r=3$. The solid lines represent the theoretical results (see Eq.~\eqref{mean_magn}), whereas the markers indicate the numerical simulation.}
    \label{mean_m}
\end{figure}

Apart from the magnetization density, as analyzed in the preceding section, mean magnetization serves as a key observable that incorporates the emerging order among the individual spins. By considering a gamma-distributed resetting density, from Eq.~\eqref{mag-def}, we obtain
\begin{align}\label{mm_time}
    \langle m(t)\rangle_r=m_0\int_{0}^{t}F(t-\tau)G(\tau)\,dt',
\end{align}
where
\begin{align}
    F(t)&=\delta(t)+r^\alpha e^{-rt}t^{\alpha-1} E_{\alpha,\alpha}\left(r^\alpha t^\alpha\right),\nonumber\\
    G(t)&=e^{-r^\ast(T)t}\left[1-r^\alpha t^\alpha E_{1,\alpha+1}^{\alpha}(-rt)\right].\nonumber
\end{align}
We refer the reader to Appendix~\ref{appA} for the detailed derivation. Here, $E_{\alpha,\beta}^{\delta}(z)$ is the three parameter Mittag-Leffler function (see Eq.~(\ref{three parameter ML})), while $E_{\alpha,\beta}(z)=E_{\alpha,\beta}^{1}(z)$ is the two-parameter Mittag-Leffler function (see Eq.~(\ref{two parameter ML})). Notably, one can recover exponential resetting with $\alpha=1$, in particular, we find the time-dependent solution of the mean magnetization, which yields
\begin{align}
    \langle m(t)\rangle_{r}=\frac{m_0}{r+r^\ast(T)}\left[r+r^\ast(T)e^{-(r+r^\ast(T))t}\right].
\end{align}
In the stationary state, the above solution reduces to 
\begin{equation}
    \langle m\rangle_r=m_0\frac{r}{r+r^\ast(T)},
\end{equation}
which essentially recovers the previously observed behavior in Refs.~\cite{magoni2020ising,vk2026ising,vk2026stochastic}. 
However, with $\alpha\neq 1$, the mean magnetization at the stationary state is found to be (see Appendix~\ref{appA})
\begin{align}\label{mean_magn}
    \langle m\rangle_r=\frac{m_0r}{\alpha r^\ast(T)}\frac{\left[r+r^\ast(T)\right]^\alpha-r^\alpha}{\left[r+r^\ast(T)\right]^\alpha}.
\end{align}
This can be rewritten as
\begin{align}
    \langle m\rangle_r 
    &= 
    \frac{m_0 }{  r^\ast(T)  \langle T\rangle_f }\left[1-  \left(1+\frac{r^\ast(T) \langle T \rangle_f }{\alpha} \right)^{-\alpha} \right] 
\end{align}    
where $\langle T\rangle_f = \alpha/r$ is the mean resetting time (mean time between two successive resettings). In the large $\alpha$ limit,, and keeping $\langle t\rangle $ fixed,  using the binomial identity $  (1+x/n)^n \rightarrow e^x$ for $n\rightarrow \infty$ one has 
    \begin{align}
   \langle m\rangle_r    & \simeq  \frac{m_0}{ r^\ast(T)   \langle T\rangle_f   }\left[1 -e^{- r^\ast(T) \langle T\rangle_f}\right], 
\end{align}
This behaviour is easily understandable since in the large $\alpha$ limit the Gamma distribution is near to a normal distribution $N\left(\alpha/r,\alpha/r^2\right)$ with mean $\alpha/r$ and width $\sqrt{\alpha}/r$. In that limit, just after a reset, the magnetization drops down exponentially as $m(t) =m_0 e^{-r^\ast(T) t}$ until a new reset events arrives after a time duration around the mean time 
$\langle T\rangle_f$ and the process is repeated again and again periodically. 
As a consequence, the mean magnetization in this almost periodic process is given by its time average over one period
\begin{align} \label{mean_m_large_alpha-1}
    \langle m\rangle_r &\simeq \frac{1}{\langle T\rangle_f} \int_0^{\langle T\rangle_f} m_0 e^{-r^\ast(T) t} dt,
\end{align}
which can be further reduced to 
\begin{equation}\label{mean_m_large_alpha}
    \langle m\rangle_r \simeq \frac{m_0}{ r^\ast(T) \langle T\rangle_f} \left[ 1- e^{-r^\ast(T)  \langle T\rangle_f} \right]
\end{equation}
In Fig.~\ref{mean_m}, we schematically illustrate the behavior of the mean magnetization with $\alpha$ for two different domains \textit{i.e.,} $r<r^\ast(T)$ and $r>r^\ast(T)$.
The leading behavior of the mean magnetization,  
$ \langle m\rangle_r\sim rm_0/[\alpha r^\ast(T)]$,
can be observed in Fig.~\ref{mean_m} at large $\alpha$--limit.

\subsection{Sharp resetting}

In contrast to the gamma-distributed resetting scenario, here we consider $f_r(t)=\delta(t-t_0)$ to analyze the 1D Ising dynamics in the presence of sharp resetting. Utilizing Eq.~\eqref{def-ness-1D}, we can deduce the NESS with $R(t)=\theta(t_0-t)$, which reads
\begin{equation}
    P_r^{st}(m)= \frac{1}{t_0}\int_{0}^{t_0}\delta(m-m(t))dt.
\end{equation}
Further simplifying the above identity, we find 
\begin{equation}\label{pst-delta}
    P_r^{st}(m) = \frac{1}{t_0 r^*(T) m},
\end{equation}
with $m\in[m_0 \exp\left(-r^*(T)t_0\right), m_0]$ and zero otherwise. Moreover, by replacing $t_0$ with the mean of the gamma-distribution \textit{i.e.,} $t_0=\alpha/r$, we arrive at
\begin{equation}\label{pst-delta-1}
    P_r^{st}(m)= \frac{r}{r^*(T)}\frac{1}{\alpha m},
\end{equation}
with the domain $m\in[m_0 \exp\left(-r^\ast(T)\alpha/r\right), m_0]$. In the large $\alpha$--limit, we find $P_{st}(m)\sim r/(r^\ast(T)\alpha m)$. Importantly, one can compare this result with the NESS for gamma resetting distribution in the limit of large $\alpha$ compared to $r\log\left(m_0/m\right)/r^\ast(T)$, which essentially indicates $m \gg m_0 \exp\left(-r^\ast(T)\alpha/r\right)$. With $\Gamma(\alpha,u) \simeq \Gamma(\alpha)$ for large $\alpha$ and fixed $u$, Eq.~\eqref{ness_1D} reduces to
\begin{equation}
    P_r^{st}(m)= \frac{r}{r^*(T)}\frac{1}{\alpha m},
\end{equation}
which becomes identical to Eq.~\eqref{pst-delta-1} with sufficiently large $\alpha$.

Utilizing Eq.~\eqref{mag-def-st}, we find the mean magnetization at the stationary state, which reads
\begin{equation}
    \langle m\rangle_{st}
    =\frac{rm_0}{(\alpha-1) r^\ast(T)}\left[1-e^{-(\alpha-1)r^{\ast}(T)/r}\right].
\end{equation}
Notably, in the large limit of $\alpha$, the above identity becomes identical to that of the gamma distribution, as indicated in Eq.~\eqref{mean_m_large_alpha}.

\section{2D Ising model under resetting}\label{sec4}

In contrast to the 1D Ising model, the 2D Ising model features a thermal phase transition occurring at $T_c \approx 2.269$ (for $J = k_B = 1$). Above this critical threshold ($T > T_c$), the system resides in a paramagnetic phase, whereas below it ($T < T_c$), spontaneous magnetization emerges in the ferromagnetic phase.

However, when subjected to stochastic resetting, this standard phase diagram becomes significantly richer. Under exponential resetting, an additional pseudoferro phase appears for $T > T_c$. Meanwhile, power-law resetting induces a quasiferro phase above $T_c$, while dividing the $T < T_c$ regime into single-peaked and dual-peaked ferromagnetic phases. Here, we extend this line of inquiry by investigating the effects of gamma-distributed resetting on the 2D Ising model. In what follows, we investigate the effects of gamma-distributed resetting on the 2D Ising model. Since two-dimensional Glauber dynamics lacks an exact analytical solution, unlike in 1D, we estimate the stationary-state properties by employing the well-known late-time approximation~\cite{stauffer1997relaxation}, as previously adopted in Refs.~\cite{magoni2020ising,magoni2019ising,vk2026ising}. In the sections that follow, we analyze the effect of intermittent restarts on the system's dynamics across three distinct thermal regimes: (i) $T > T_c$, (ii) $T < T_c$, and (iii) $T = T_c$.

\begin{figure}[h!]
    \centering
    \includegraphics[width=\linewidth]{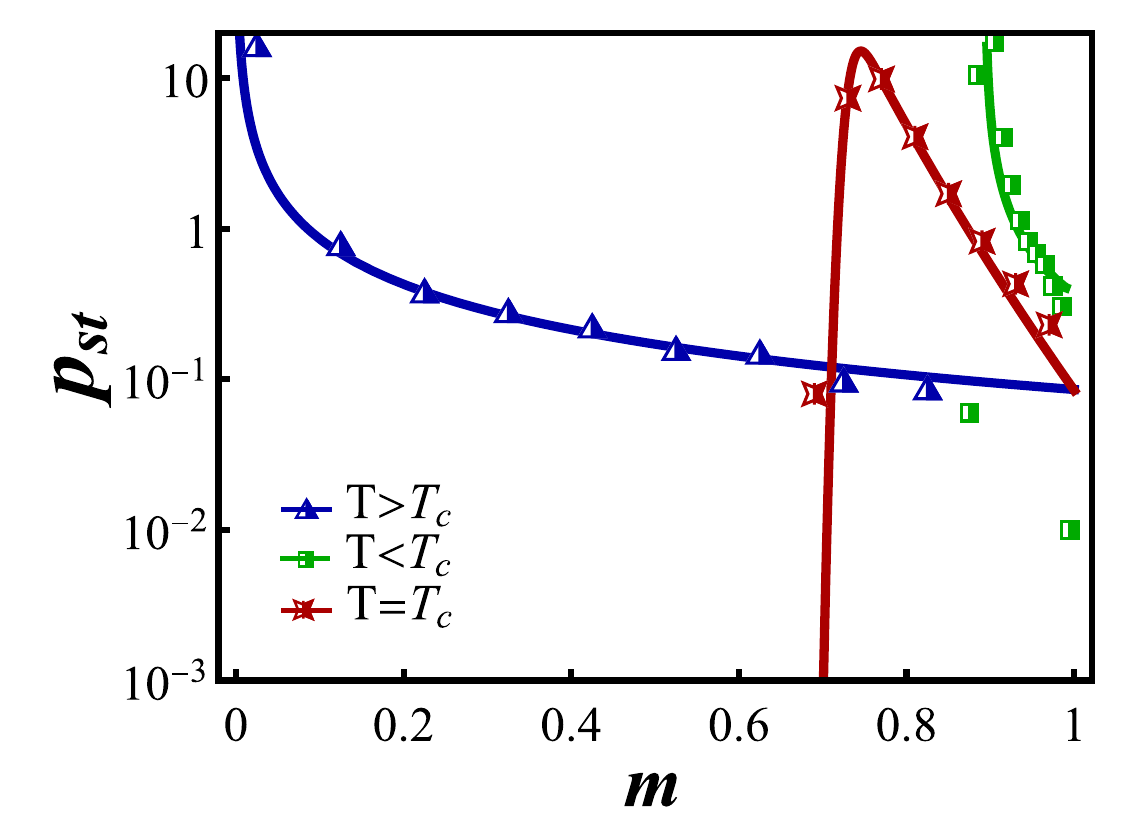}
    \caption{Qualitative behavior of the stationary state of magnetization density $p_{st}$ in $2D$ Ising model, in the presence of resetting. Blue solid line represents theoretical result of $p_{st}$ for the paramagnetic regime as described in Eq.~\eqref{pst-ness-para}, and the markers indicate the numerical results. Additionally, by setting $T<T_c$ we numerically validate the theoretical analysis with the numerical simulations for the ferromagnetic domain. Here, the solid green line represents the behavior of $p_{st}$, as described in Eq.~\eqref{pst-ness-ferro}; alongside the makers indicate the numerical results. Similarly, with $T=T_c$, the qualitative behavior of $p_{st}$ (see Eq.~\eqref{pst-ness-critical}) is indicated with red solid line with markers, indicating the numerical results. Note that, all plots have been analyzed by keeping fixed resetting rate $r=0.2$ and $\alpha=20$.}
    \label{fig-ness-2d}
\end{figure}

\subsection{Paramagnetic phase \texorpdfstring{$T>T_c$}{T>Tc}}

We begin with the high-temperature regime ($T > T_c$), where the reset-free system settles into a paramagnetic steady state with $m = 0$. Starting from an initial magnetization $m_0$, the magnetization is expected to decay exponentially toward equilibrium, scaling at large times as
\begin{align}
    m(t)\sim a_1 e^{-\lambda_1t}.
\end{align}
In the late-time approximation, we assume that this exponential form holds for all times and set $a_1 = m_0$. The subsequent derivation follows the same analytical framework established for the 1D case for $m_0\rightarrow a_1$, $1-\gamma=r^\ast(T)\rightarrow \lambda_1$. Therefore, the magnetization density has the form of eq.~(\ref{density_1D}) for $m\in[0,a_1]$, where $t^\ast=\log{(a_1/m)}/r^\ast(T)$, $r^\ast(T)=\lambda_1$. In the long time limit, it becomes (see Appendix~\ref{appB1})
\begin{align}\label{pst-ness-para}
    P_r^{st}(m)\sim 
    \frac{r\left(a_1/m\right)}{a_1\lambda_1}\frac{\Gamma\left(\alpha,r/\lambda_1\,\log\left(a_1/m\right)\right)}{\Gamma(1+\alpha)}.
\end{align}
Moreover, the mean magnetization at the stationary state reads
\begin{align}
    \langle m\rangle_r=\frac{a_1r}{\alpha \lambda_1}\frac{\left[r+\lambda_1\right]^\alpha-r^\alpha}{\left[r+\lambda_1\right]^\alpha}.
\end{align}
consequently, we observe a quasiferro phase with the bound $r<\lambda_1$ and $0<\alpha<1$, where the magnetization PDF has two peaks diverging peaks at $m=0$ and $m=a_1=m_0$, respectively with an intermediate minimum at $m^\ast$. One can find the value of $m^\ast$ by analyzing the slope near this \textit{i.e.,}$\left.\frac{\partial}{\partial m}P_{r}^{st}(m)\right|_{m=m^\ast}=0$, further this reduces to the following identity:
\begin{align}\label{extremum2}
    \left(r/\lambda_1\right)^\alpha\left(a_1/m^\ast\right)^{-r/\lambda_1}&\log^{\alpha-1}\left(a_1/m^\ast\right)\nonumber\\&=\Gamma\left(\alpha,r/\lambda_1\,\log\left(a_1/m^\ast\right)\right).
\end{align}
For $r<\lambda_1$ and $\alpha\ge 1$ we observe the paramagnetic phase as described in Fig.~\ref{fig-ness-2d}. Moreover, in the regime $r>\lambda_1$ and $0<\alpha<1$, we observe a pseudo-ferromagnetic phase, while for $r>\lambda_1$ and $\alpha>1$ the density has a maximum at $m^\ast$ which moves to smaller values of $m$ as $\alpha$ increases.
 
Notably, with $\alpha=1$, we recover previously known result in the presence of exponential resetting~\cite{magoni2020ising}, which reads
\begin{align}
    P_r^{st}(m)=\frac{r}{\lambda_1a_1^{r/\lambda_1}}m^{r/\lambda_1-1}
\end{align}
for $m\in(0,a_1]$, and mean magnetization of form
\begin{align}
    \langle m\rangle_r=a_1\frac{r}{r+\lambda_1}.
\end{align}

\subsection{Ferromagnetic phase $T<T_c$}

For $T < T_c$, the underlying dynamics (without resetting) equilibrates to a ferromagnetic state with finite magnetization $m_{\text{eq}}$. Starting from an initial magnetization $m_0 \neq m_{\text{eq}}$, the late-time relaxation follows a stretched exponential form:
\begin{equation}
    m(t) \approx m_{\text{eq}} \pm a e^{-b t^c},
\end{equation}
with $a>0$, $b>0$, $0<c<1$, which means that the magnetization is in the interval $[m_{eq},m_{eq}+ a]$ if $m_0>m_{eq}$ or in the interval $[m_{eq}-a,m_{eq}]$ if $m_0<m_{eq}$. Thus, for the magnetization density, we obtain (see Appendix~\ref{appB2})
\begin{align}
    P_r(m,t)=&\dfrac{1}{bc\Gamma(\alpha)}\frac{1}{|m-m_{eq}|}\frac{\Gamma\left(\alpha,r\,T(m)\right)}{[T(m)]^{c-1}}\nonumber\\
    &\times\left[\delta\left(t-T(m)\right)+r^\alpha e^{-r\left[t-T(m)\right]}\right]\nonumber\\
    &\times\big(t-T(m)\big)^{\alpha-1}E_{\alpha,\alpha}\big(r^\alpha[t-T(m)]^\alpha\big),
\end{align}
where, $T(m)=\left[\log\left|\frac{a}{m-m_{eq}}\right|^{1/b}\right]^{1/c}$. In the long-time limit, the magnetization PDF converges to the NESS given by
\begin{align}\label{pst-ness-ferro}
    P_r^{st}(m)=&\frac{r}{bc\Gamma(1+\alpha)}\frac{1}{|m-m_{eq}|}\nonumber\\
    &~~~~\times\frac{\Gamma\left(\alpha,r\left[\log\left|\frac{a}{m-m_{eq}}\right|^{1/b}\right]^{1/c}\right)}{\left[\log\left|\frac{a}{m-m_{eq}}\right|^{1/b}\right]^{(c-1)/c}}.
\end{align}
Importantly, depending on the limiting value of $m$ \textit{i.e.,} $m\approx m_{eq}$ and $m-m_{eq}\approx \pm a$, we get
\begin{widetext}
\begin{align}
    P_r^{st}(m)=\left\lbrace\begin{array}{ll}
    \frac{r^\alpha}{bc\Gamma(1+\alpha)|m-m_{eq}|}\left[\log\left|\frac{a}{m-m_{eq}}\right|^{1/b}\right]^{(\alpha-c)/c}\times\exp\left(-\left[\log\left|\frac{a}{m-m_{eq}}\right|^{1/b}\right]^{1/c}\right),     & \text{for}\quad  m\approx m_{eq}, \\
    \frac{r}{bc\alpha|m-m_{eq}|}\left[\log\left|\frac{a}{m-m_{eq}}\right|^{1/b}\right]^{(1-c)/c},     & \text{for}\quad m-m_{eq}\approx\pm a. 
    \end{array}\right.
\end{align}
\end{widetext}

From here, we conclude that for $m\approx m_{eq}$ the magnetization density approaches zero for $bc<1$ or for $bc=1$ and $\alpha<c$. For $bc=1$ and $\alpha=c$ it approaches 1, while for $bc=1$ and $\alpha>c$, as well as for $bc>1$, the magnetization density diverges at $m=m_{eq}$. For $m-m_{eq}\approx\pm a$ the magnetization density also approaches zero for $c<1$, equals $r/(\alpha a b)$ for $c=1$ and diverges for $c>1$. Therefore, there is a maximum magnetization density in between, which is clearly observed in Fig.~\ref{fig-ness-2d} since for both simulation parameters $b$ and $c$ it is satisfied $bc<1$ and $c<1$. 

For the mean magnetization, we obtain (see Appendix~\ref{appB2})
\begin{widetext}
\begin{align}
    \langle m(t)\rangle_r=m_{eq}\pm a\left[ \frac{\Gamma(\alpha,rt)}{\Gamma(\alpha)}e^{-bt^c}+r^\alpha \int_{0}^{t}e^{-r(t-t')}(t-t')^{\alpha-1}E_{\alpha,\alpha}\left(r^\alpha(t-t')^\alpha\right)\frac{\Gamma(\alpha,rt')}{\Gamma(\alpha)}e^{-bt'^c}dt'\right].
\end{align}
\end{widetext}
In the long time limit, the stationary mean magnetization becomes
\begin{align}
    \langle m \rangle_r
    \sim m_{eq}\pm\frac{ra}{\alpha}\left.\mathcal{L}\left[\frac{\Gamma(\alpha,rt)}{\Gamma(\alpha)}e^{-bt^c}\right]\right|_{s=0}.
\end{align}
We note that for some specific values of $\alpha$ and $c$ there are exact results for the Laplace transform. 

For $\alpha=1$, we recover the results for the case of exponential resetting. Thus, the stationary magnetization density becomes~\cite{magoni2020ising}
\begin{align}
    P_r^{st}(m)=\frac{r}{bc}\frac{1}{|m-m_{eq}|}\frac{\exp\left(-r\left[\log\left|\frac{a}{m-m_{eq}}\right|^{1/b}\right]^{1/c}\right)}{\left[\log\left|\frac{a}{m-m_{eq}}\right|^{1/b}\right]^{(c-1)/c}},
\end{align}
while the mean magnetization in the long-time limit can be represented in terms of the Fox $H$-function $H_{p,q}^{m,n}(z)$ (see Eq.~(\ref{H_integral})) as
\begin{align}
    \langle m \rangle_r
    \sim m_{eq}\pm aH_{1,1}^{1,1}\left[\frac{b}{r^c}\left|\begin{array}{cc}
        (0,c)  \\
         (0,1) 
    \end{array}\right.\right].
\end{align}

\subsection{At critical point $T=T_c$}

At the critical temperature ($T = T_c$), the reset-free system undergoes a continuous phase transition characterized by power-law scaling across various observables, governed by standard critical exponents. Focusing on the temporal evolution of the magnetization, its late-time decay follows the power-law form 
\begin{align}
    m(t)\approx b_c t^{-\phi}, 
\end{align}
where $\phi = \beta/(\nu z)$. At early times, we approximate the dynamics via $m(t) \approx m_0 + A t^{\zeta}$. Once $b_c$ and $\phi$ are determined, the parameters $A$ and $\zeta$ are obtained by matching the short- and long-time forms at a crossover time $t'$, chosen as the earliest time at which the asymptotic scaling $b_c t^{-\phi}$ accurately captures the numerical data. Incorporating these piecewise approximations into our analysis, we obtain (see Appendix~\ref{appB3})
\begin{align}
    P_{r}(m,t)=&\frac{[b_c/m]^{1/\phi}}{\Gamma(\alpha)\phi m}\Gamma\left(\alpha,r[b_c/m]^{1/\phi}\right)\nonumber\\&\times\Big[\delta\left(t-T(m)\right)+r^\alpha e^{-r\left[t-T(m)\right]}\nonumber\\&\times(t-T(m))^{\alpha-1}E_{\alpha,\alpha}\left(r^\alpha[t-T(m)]^\alpha\right)\Big],
\end{align}
where $T(m)=\left(b_c/m\right)^{1/\phi}$.

At the critical point, the relaxation law of the magnetization is given by
\begin{align}
    m(t)\approx b_c t^{-\phi}, 
\end{align}
where $\phi=\beta/(\nu z)$, $\nu$ and $\beta$ are respectively the correlation length and the order parameter critical exponents, while $z$ is the dynamical critical exponent. In the long time limit, we find the stationary magnetization density,
\begin{align}
    P_r^{st}(m)&=\frac{r[b_c/m]^{1/\phi}}{\Gamma(1+\alpha)\,\phi\, m}\Gamma\left(\alpha,r\left[b_c/m\right]^{1/\phi}\right).\label{pst-ness-critical}
\end{align}
Introducing a scale variable $y=mr^{-\phi}$, we conclude that the magnetization density has a scaling regime for $m\rightarrow0$, $r\rightarrow0$ and $mr^{-\phi}$ fixed of the form
\begin{align}
    P_{r}^{st}(m)\approx r^{-\phi}G_{\alpha}(mr^{-\phi})
\end{align}
with $$G_\alpha(y)=\frac{b_c^{1/\phi}}{\alpha\phi}y^{-1/\phi-1}\frac{\Gamma(\alpha,[b_c/y]^{1/\phi})}{\Gamma(\alpha)}.$$For very small $y\rightarrow0$ (e.g., small magnetization, $m\rightarrow0$), the magnetization density rapidly decays to zero,
\begin{align}
    P_r^{st}(m)&\sim\frac{[b_c/y]^{\alpha/\phi}}{\Gamma(1+\alpha)\phi r^\phi y}\exp\left(-\left[b_c/y\right]^{1/\phi}\right)\nonumber\\&=\frac{r^\alpha [b_c/m]^{\alpha/\phi}}{\Gamma(1+\alpha)\phi m}\exp\left(-r\left[b_c/m\right]^{1/\phi}\right).
\end{align}

For the mean magnetization, we find
\begin{widetext}
\begin{align}
    \langle m(t) \rangle_r=\frac{b_c}{\Gamma(\alpha)}\Big[\Gamma(\alpha,rt)t^{-\phi}+r^\alpha\int_{0}^{t}  e^{-r(t-t')}(t-t')^{\alpha-1}E_{\alpha,\alpha}\left(r^\alpha(t-t')^\alpha\right)\Gamma(\alpha,rt')t'^{-\phi}dt'\Big].
\end{align}
\end{widetext}
In the long time limit it saturates to
\begin{align}
    \langle m \rangle_r
    \sim \frac{b_cr^{\phi}}{1-\phi}\frac{\Gamma(1+\alpha-\phi)}{\Gamma(1+\alpha)}.
\end{align}

For $\alpha=1$, we recover the known result for the case of exponential resetting. Thus, the stationary magnetization density and mean magnetization, respectively, become, see Ref.~\cite{magoni2020ising},
\begin{align}
    P_r^{st}(m)=\frac{r[b_c/m]^{1/\phi}}{\phi\, m}\exp\left(-r\left[b_c/m\right]^{1/\phi}\right),
\end{align}
and 
\begin{align}
    \langle m \rangle_r=b_cr^{\phi}\Gamma(1-\phi).
\end{align}

\subsection{Simulation details}

The graphical representation of the stationary magnetization density for $T<T_{c}$, $T>T_{c}$ and at the critical temperature $T=T_{c}$ is shown in Fig.~\ref{fig-ness-2d}. We observe good agreement between analytical results and the numerical results from the Monte Carlo simulations. Details on the Monte Carlo simulations are given insee Appendix~\ref{appB4}.

\section{Summary}\label{sec5}

In this paper, we analyze the influence of the gamma-distributed resetting on the magnetization density and mean magnetization of the 1D and 2D Ising models. We show that due to this resetting mechanism, both systems approach non-trivial non-equilibrium stationary states. New phases have been observed, for example, pseudoferro phase, single- and double-peak behavior of the stationary magnetization density for temperatures above the critical temperature. We also show that in the large $\alpha$ limit, the results obtained for the gamma-distributed resetting correspond to those obtained for sharp resetting. We also performed Monte Carlo simulations for confirmation of the analytical results.    
In summary, we have presented a comprehensive analytical and numerical investigation of the one- and two-dimensional nearest-neighbor Glauber--Ising models subjected to stochastic resetting with gamma-distributed inter-reset times. By incorporating the gamma waiting-time distribution into the renewal formalism~\cite{chechkin2018random,evans2020stochastic,maso2019transport}, we systematically examined how non-Markovian resetting statistics govern both the transient evolution and the long-time non-equilibrium stationary states (NESS) of the magnetization density and the mean magnetization across all temperature regimes. Because the gamma distribution decays exponentially at large times, the system is guaranteed to reach a well-defined NESS for any positive shape parameter $\alpha > 0$ and rate $r > 0$, avoiding the nonstationary breakdown observed in heavy-tailed power-law resetting for small tail exponents~\cite{vk2026ising,vk2026ising}. Furthermore, varying $\alpha$ provides a continuous analytical bridge between bursty, small-interval resetting ($0 < \alpha < 1$), standard memoryless Poissonian resetting ($\alpha = 1$)~\cite{magoni2020ising}, and regular, deterministic sharp resetting in the large-$\alpha$ limit ($\alpha \to \infty$)~\cite{radice2022diffusion}.

For the one-dimensional Ising model, where equilibrium thermal fluctuations suppress long-range order at any finite temperature ($T_c = 0$), we obtained exact closed-form expressions for the time-dependent magnetization density and mean magnetization in terms of two- and three-parameter Mittag-Leffler functions, alongside exact stationary expressions involving upper incomplete gamma functions. Contrary to exponential resetting, which yields only paramagnetic and pseudoferromagnetic phases~\cite{magoni2020ising}, and power-law resetting, which yields only a double-peaked quasiferromagnetic phase~\cite{vk2026ising}, gamma-distributed resetting partitions the $(r, \alpha)$ parameter space into four qualitatively distinct stationary regimes. Specifically, for weak resetting rates ($r < r^*(T)$), increasing $\alpha$ induces a transition from a non-divergent quasiferromagnetic state ($0 < \alpha < 1$), characterized by a power-law-logarithmic divergence at $m = 0$, a finite peak at $m = m_0$, and an interior minimum, to a monotonically decaying paramagnetic phase ($\alpha \ge 1$). Conversely, for strong resetting rates ($r > r^*(T)$), the system crosses over from a monotonically growing pseudoferromagnetic phase ($0 < \alpha < 1$) to a unimodal phase ($\alpha > 1$) in which the stationary density vanishes at $m = 0$ and develops a tunable interior maximum that shifts continuously toward smaller magnetization values as $\alpha$ grows.

In two dimensions, where a finite-temperature continuous phase transition occurs at $T_c \approx 2.269$, we combined the renewal framework with the asymptotic Glauber relaxation laws to characterize the resetting-induced stationary states across all three thermodynamic regimes. In the high-temperature paramagnetic phase ($T > T_c$), the exponential decay of magnetization maps directly onto the one-dimensional structure, reproducing all four stationary phases in the $(r, \alpha)$ plane. In the low-temperature ferromagnetic phase ($T < T_c$), the interplay between stretched-exponential domain relaxation and gamma-distributed restarts yields exact stationary densities that vanish at both boundaries ($m \approx m_{\mathrm{eq}}$ and $m - m_{\mathrm{eq}} \approx \pm a$) and exhibit an interior peak for $c < 1$ and $bc < 1$, while the stationary mean magnetization is captured exactly in terms of Fox $H$-functions. Exactly at the critical temperature ($T = T_c$), the stationary magnetization distribution retains the scaling form $P_r^{\mathrm{st}}(m) \approx r^{-\phi} G_\alpha(m r^{-\phi})$ with an essential exponential singularity as $m \to 0$, but acquires an $\alpha$-dependent algebraic prefactor that modulates the small-$m$ suppression and yields a closed-form expression for the critical stationary mean magnetization. Across both one and two dimensions, we further demonstrated that in the limit $\alpha \gg 1$, the stationary magnetization statistics converge asymptotically to those of a sharp resetting protocol with deterministic period $t^* = (\alpha - 1)/r$. All analytical predictions were validated against extensive Monte Carlo simulations, showing excellent agreement.

Overall, our results demonstrate that tuning the temporal regularity of resetting events offers a versatile mechanism for sculpting collective probability distributions and controlling nonequilibrium phase behavior in interacting spin systems~\cite{nagar2023stochastic}. Beyond the nearest-neighbor Ising model, the analytical framework developed here naturally invites several promising extensions. Future investigations could explore the impact of gamma-distributed and other non-Poissonian resetting protocols on infinite-range mean-field models~\cite{vk2026stochastic}, multi-state spin systems such as the Potts and clock models, and systems with conserved order parameters evolving under Kawasaki dynamics. Additionally, characterizing spatial two-point correlation functions, domain-growth kinetics, and thermodynamic cost or entropy production under non-Markovian resetting remains an exciting direction for understanding controlled nonequilibrium phase transitions.

\acknowledgments{TS acknowledges the support and hospitality of the Laboratory of Theoretical Physics and Chemistry, University of Lorraine, in Nancy, where this study was initiated. DK acknowledges research funding under the ANR-22-CE30-0004-01 project UNIOPEN.
AP acknowledges research funding under the scheme
ANRF/ARGM/2025/001623 from ANRF, India and research support from the Department of Science and Technology, India, SERB Start-up Research Grant Number SRG/2022/000080. SP and AP gratefully acknowledge research support from the Department of Atomic Energy, Government of India via the Apex project ``Modelling Structure \& Dynamics of Soft Matter''. 
}

\section{Data availability statement}
All data that support the findings of this study are included within the article and the appendices. The data can be made available upon reasonable request from the authors.

\newpage

\onecolumngrid



\begin{appendix}

\section{1D Ising model under gamma-distributed resetting: magnetization density and mean magnetization}\label{appA}

In this section, first we provide a complete derivation of Eq.~\eqref{ness_1D} of the main text. By considering Eqs.~\eqref{def-gamma-t} and \eqref{Lap-cum-r}, from Eq.~\eqref{def-ness-1D}, one can write
\begin{align}
    \hat{P}_r(m,s)&=\frac{(s+r)^\alpha}{(s+r)^\alpha-r^\alpha}\int_{0}^{\infty}e^{-st}\frac{\Gamma(\alpha,rt)}{\Gamma(\alpha)}\delta\left(m-m_0e^{-(1-\gamma)t}\right)dt.
\end{align}
To calculate the above integral, we replace $y=m_0\,e^{-(1-\gamma)t}$, further this can be rewritten in the following way: $t=-\frac{1}{1-\gamma}\log\left(y/m_0\right)$. With $dt=-\frac{1}{1-\gamma}\frac{dy}{y}$, we obtain
\begin{align}
    \hat{P}_r(m,s)&=\frac{(s+r)^\alpha}{(s+r)^\alpha-r^\alpha}\frac{1}{\Gamma(\alpha)(1-\nu)}\int_{0}^{m_0}e^{\frac{s}{1-\gamma}\log(y/m_0)}\Gamma\left(\alpha,-\frac{r}{1-\gamma}\log(y/m_0)\right)\delta\left(m-y\right)\frac{dy}{y}\nonumber\\&=\frac{(s+r)^\alpha}{(s+r)^\alpha-r^\alpha}\frac{1}{\Gamma(\alpha)r^\ast(T)m_0}(m/m_0)^{s/r^\ast(T)-1}\Gamma\left(\alpha,-\frac{r}{r^\ast(T)}\log(m/m_0)\right), \quad m\in[0,m_0],
\end{align}
where $r^\ast(T)=1-\gamma=1-\text{tanh}\left(\frac{2J}{k_BT}\right)$. Next, by performing the inverse Laplace transform, the above relation reads
\begin{align}
    P_r(m,t)=&\frac{1}{\Gamma(\alpha)r^\ast(T)m}\Gamma\left(\alpha,-\frac{r}{r^\ast(T)}\log(m/m_0)\right)\nonumber\\&\times\int_{0}^{t}\left[\delta(t-\tau)+r^\alpha e^{-rt}(t-\tau)^{\alpha-1}E_{\alpha,\alpha}\left(r^\alpha(t-\tau)^\alpha\right)\right] \delta\left(\tau-\frac{1}{r^\ast(T)}\log{(m_0/m)}\right)\,d\tau\nonumber\\=&\frac{1}{\Gamma(\alpha)r^\ast(T)m}\Gamma\left(\alpha,r t'\right)\left[\delta\left(t-t'\right)+r^\alpha e^{-r(t-t')}(t-t')^{\alpha-1}E_{\alpha,\alpha}\left(r^\alpha(t-t')^\alpha\right)\right], \quad m\in[0,m_0],
\end{align}
where $t'=\frac{1}{r^\ast(T)}\log{(m_0/m)}$ and $E_{\alpha,\beta}(z)$ is the two parameter Mittag-Leffler function~(\ref{two parameter ML}). Here we use the Laplace transform formula~(\ref{Laplace ML3_1}) for the Mittag-Leffler function.
In the long time limit, by using the asymptotic behavior of the Mittag-Leffler function~(\ref{ml_asumpt_plus}), we obtain
\begin{align}\label{ness_1D_app}
    P_r^{st}(m)=\frac{1}{\Gamma(1+\alpha)}\frac{r}{mr^\ast(T)}\Gamma\left(\alpha,\frac{r}{r^\ast(T)}\log\left(\frac{m_0}{m}\right)\right),
\end{align}
as reported in the main text in Eq.~\eqref{ness_1D}.

Additionally, with $\alpha=1$, we can recover NESS with exponential resetting~\cite{magoni2020ising,vk2026ising,vk2026stochastic} Eq.~\eqref{ness_1D_app} reduces to
\begin{align}
    P_r^{st}(m)=\frac{r/r^\ast(T)}{m_0}\frac{\left(\frac{m}{m_0}\right)^{r/r^\ast(T)}}{\left(\frac{m}{m_0}\right)}=\frac{r/r^\ast(T)}{m_0}\left(\frac{m}{m_0}\right)^{r/r^\ast(t)-1}, \quad m\in[0,m_0].
\end{align}
To find the mean magnetization as a function of time, we start with the mean magnetization in the Laplace domain (see Eq.~\eqref{mm_lap_def}), utilizing Eqs.~\eqref{Lap-cum-r} and \eqref{1D-glauber}, we get
\begin{align}
    \langle \hat{m}(s)\rangle_r&=m_0\frac{(s+r)^\alpha}{(s+r)^\alpha-r^\alpha}\mathcal{L}\left[\frac{\Gamma(\alpha,rt)}{\Gamma(\alpha)}e^{-r^\ast(T)t}\right]\nonumber\\&=m_0\frac{(s+r)^\alpha}{(s+r)^\alpha-r^\alpha}\times\frac{1}{s+r^\ast(T)}\times\frac{(s+r+r^\ast(T))^\alpha-r^\alpha}{(s+r+r^\ast(T))^\alpha}.
\end{align}
By performing the inverse Laplace transform, we finally arrive at
\begin{align}\label{mm_time2}
    \langle m(t)\rangle_r=m_0\int_{0}^{t}F(t-t')G(t')\,dt',
\end{align}
with
\begin{align}
    F(t)&=\mathcal{L}^{-1}\left[\frac{(s+r)^\alpha}{(s+r)^\alpha-r^\alpha}\right]=\mathcal{L}^{-1}\left[1+\frac{r^\alpha}{(s+r)^\alpha-r^\alpha}\right]=\delta(t)+r^\alpha e^{-rt}t^{\alpha-1} E_{\alpha,\alpha}\left(r^\alpha t^\alpha\right),\nonumber\\
    G(t)&=\mathcal{L}^{-1}\left[\frac{1}{s+r^\ast(T)}\right]-r^\alpha\mathcal{L}^{-1}\left[\frac{(s+r^\ast(T))^{-1}}{(s+r+r^\ast(T))^\alpha}\right]=e^{-r^\ast(T)t}\left[1-r^\alpha t^\alpha E_{1,\alpha+1}^{\alpha}(-rt)\right],\nonumber
\end{align}
as reported in Eq.~\eqref{mm_time} of main text. With $\alpha=1$ (exponential resetting), we arrive at
\begin{align}
    \langle m(t)\rangle_{r}=\frac{m_0}{r+r^\ast(T)}\left[r+r^\ast(T)e^{-(r+r^\ast(T))t}\right].
\end{align}
With an arbitrary value of $\alpha$, the stationary magnetization reads
\begin{align}
    \langle m\rangle_{r}=\frac{r}{\alpha}\int_{0}^{\infty}\frac{\Gamma(\alpha,rt)}{\Gamma(\alpha)}m_0e^{-(1-\gamma)t}dt=\frac{m_0r}{\Gamma(1+\alpha)}\mathcal{L}\left.\left[\Gamma(\alpha,rt)\right]\right|_{s=r^\ast(T)},
\end{align}
from where it follows
\begin{align}\label{mean_magn_app}
    \langle m\rangle_r=\frac{m_0r}{\alpha r^\ast(T)}\frac{\left[r+r^\ast(T)\right]^\alpha-r^\alpha}{\left[r+r^\ast(T)\right]^\alpha},
\end{align}
as reported in Eq.~\eqref{mean_magn} of the main text.

\section{2D Ising model under gamma-distributed resetting: magnetization density and mean magnetization}\label{appB}

\subsection{Paramagnetic phase $T>T_c$}\label{appB1}

For this phase the results for the 1D Ising model can be easily applied since the magnetization law is of exponential form, i.e.,  
\begin{align}
    m(t)\sim a_1 e^{-\lambda_1t}.
\end{align}
So, all the results obtained for the 1D Ising model can be applied here for $m_0\rightarrow a_1$, $1-\gamma=r^\ast(T)\rightarrow \lambda_1$. Therefore, for the magnetization density in the long time limit, we have
\begin{align}\label{pst-ness-para_app}
    P_r^{st}(m)\sim \frac{r}{\alpha}\int_{0}^{\infty}\frac{\Gamma(\alpha,rt)}{\Gamma(\alpha)}\delta\left(m-a_1e^{-\lambda_1t}\right)dt=\frac{1}{\Gamma(1+\alpha)}\frac{r}{a_1\lambda_1}\left(\frac{a_1}{m}\right)\Gamma\left(\alpha,\frac{r}{\lambda_1}\log\left(\frac{a_1}{m}\right)\right),
\end{align}
while for the mean magnetization
\begin{align}
    \langle m\rangle_r=\frac{a_1r}{\alpha \lambda_1}\frac{\left[r+\lambda_1\right]^\alpha-r^\alpha}{\left[r+\lambda_1\right]^\alpha}.
\end{align}
For $\alpha=1$ they reduce to the well known result in presence of exponential  resetting~\cite{magoni2020ising}
\begin{align}
    P_r^{st}(m)=\frac{r/\lambda_1}{a_1}\left(\frac{m}{a_1}\right)^{r/\lambda_1-1}=\frac{r}{\lambda_1a_1^{r/\lambda_1}}m^{r/\lambda_1-1}, \quad m\in(0,a_1],
\end{align}
\begin{align}
    \langle m\rangle_r=a_1\frac{r}{r+\lambda_1}.
\end{align}

\subsection{Ferromagnetic phase $T<T_c$}\label{appB2}

For the feromagnetic phase the magnetization can be described by the following law
\begin{align}
    m(t)\approx m_{eq}\pm ae^{-bt^c}, \quad a>0, \quad b>0, \quad 0<c<1.
\end{align}
Thus, for the magnetization density we have
\begin{align}
    \hat{P}_r(m,s)=\frac{(s+r)^\alpha}{(s+r)^\alpha-r^\alpha}\int_{0}^{\infty}e^{-st}\,\frac{\Gamma(\alpha,rt)}{\Gamma(\alpha)}\delta\left(m-\left[m_{eq}\pm ae^{-bt^c}\right]\right)dt.
\end{align}
We use $y=m_{eq}\pm ae^{-bt^c}$, i.e., $t=\left[\log\left|\frac{a}{y-m_{eq}}\right|^{1/b}\right]^{1/c}$, $dt=\frac{1}{bc}\left[\log\left|\frac{a}{y-m_{eq}}\right|^{1/b}\right]^{-(c-1)/c}\frac{dy}{|y-m_{eq}|}$, and obtain an exact result for the density
\begin{align}
    \hat{P}_r(m,s)&=\frac{1}{bc\Gamma(\alpha)}\frac{(s+r)^\alpha}{(s+r)^\alpha-r^\alpha}\frac{\exp\left(-s\left[\log\left|\frac{a}{m-m_{eq}}\right|^{1/b}\right]^{1/c}\right)}{|m-m_{eq}|}\frac{\Gamma\left(\alpha,r\left[\log\left|\frac{a}{m-m_{eq}}\right|^{1/b}\right]^{1/c}\right)}{\left[\log\left|\frac{a}{m-m_{eq}}\right|^{1/b}\right]^{(c-1)/c}}.
\end{align}
By inverse Laplace transform, we find
\begin{align}
    P_r(m,t)=&\frac{1}{bc\Gamma(\alpha)}\frac{1}{|m-m_{eq}|}\frac{\Gamma\left(\alpha,r\,T(m)\right)}{[T(m)]^{c-1}}\left[\delta\left(t-T(m)\right)+r^\alpha e^{-r\left[t-T(m)\right]}\right](t-T(m))^{\alpha-1}E_{\alpha,\alpha}\left(r^\alpha[t-T(m)]^\alpha\right),
\end{align}
where $T(m)=\left[\log\left|\frac{a}{m-m_{eq}}\right|^{1/b}\right]^{1/c}$. In the long time limit, we find the stationary magnetization density
\begin{align}\label{pst-ness-ferro_app}
    P_r^{st}(m)&=\frac{r}{bc\Gamma(1+\alpha)}\frac{1}{|m-m_{eq}|}\frac{\Gamma\left(\alpha,r\left[\log\left|\frac{a}{m-m_{eq}}\right|^{1/b}\right]^{1/c}\right)}{\left[\log\left|\frac{a}{m-m_{eq}}\right|^{1/b}\right]^{(c-1)/c}}.
\end{align}
For the two limiting cases $m\approx m_{eq}$ and $m-m_{eq}\approx \pm a$, we find
\begin{align}
    P_r^{st}(m)=\left\lbrace\begin{array}{ll}
    \frac{r^\alpha}{bc\Gamma(1+\alpha)|m-m_{eq}|}\left[\log\left|\frac{a}{m-m_{eq}}\right|^{1/b}\right]^{(\alpha-c)/c}\exp\left(-\left[\log\left|\frac{a}{m-m_{eq}}\right|^{1/b}\right]^{1/c}\right),     & \text{for}\quad  m\approx m_{eq}, \\
    \frac{r}{bc\alpha|m-m_{eq}|}\left[\log\left|\frac{a}{m-m_{eq}}\right|^{1/b}\right]^{(1-c)/c},     & \text{for}\quad m-m_{eq}\approx\pm a. 
    \end{array}\right.
\end{align}

For the mean magnetization, we obtain
\begin{align}
    \langle \hat{m}(s) \rangle_r=\frac{(s+r)^\alpha}{(s+r)^\alpha-r^\alpha}\int_{0}^{\infty}e^{-st}\,\frac{\Gamma(\alpha,rt)}{\Gamma(\alpha)}\left(m_{eq}\pm ae^{-bt^c}\right)\,dt=\frac{m_{eq}}{s}\pm a\frac{(s+r)^\alpha}{(s+r)^\alpha-r^\alpha}\,\mathcal{L}\left[\frac{\Gamma(\alpha,rt)}{\Gamma(\alpha)}e^{-bt^c}\right],
\end{align}
which by inverse Laplace transform we find
\begin{align}
    \langle m(t)\rangle_r=m_{eq}\pm a\left[ \frac{\Gamma(\alpha,rt)}{\Gamma(\alpha)}e^{-bt^c}+r^\alpha \int_{0}^{t}e^{-r(t-t')}(t-t')^{\alpha-1}E_{\alpha,\alpha}\left(r^\alpha(t-t')^\alpha\right)\frac{\Gamma(\alpha,rt')}{\Gamma(\alpha)}e^{-bt'^c}dt'\right].
\end{align}

In the long time limit, by using the asymptotic expansion formula~(\ref{ml_asumpt_plus}) for the Mittag-Leffler function, for the stationary mean magnetization we obtain
\begin{align}
    \langle m \rangle_r=\frac{r}{\alpha}\int_{0}^{\infty}\frac{\Gamma(\alpha,rt)}{\Gamma(\alpha)}\left(m_{eq}\pm ae^{-bt^c}\right)\,dt=m_{eq}\pm\frac{ra}{\alpha}\left.\mathcal{L}\left[\frac{\Gamma(\alpha,rt)}{\Gamma(\alpha)}e^{-bt^c}\right]\right|_{s=0}.
\end{align}
We note that for some specific values of $\alpha$ and/or $c$ there are exact results for the integral in the mean magnetization. 

For $\alpha=1$, we obtain the results in the case of exponential resetting. Thus, for the magnetization density in the long time limit it follows~\cite{magoni2020ising}
\begin{align}
    P_r^{st}(m)=\frac{r}{bc}\frac{1}{|m-m_{eq}|}\frac{\exp\left(-r\left[\log\left|\frac{a}{m-m_{eq}}\right|^{1/b}\right]^{1/c}\right)}{\left[\log\left|\frac{a}{m-m_{eq}}\right|^{1/b}\right]^{(c-1)/c}}.
\end{align}
The mean magnetization in the long time limit can be represented in terms of the Fox $H$-function $H_{p,q}^{m,n}(z)$, see eq.~(\ref{H_integral}), i.e.,
\begin{align}
    \langle m \rangle_r=m_{eq}\pm ra\int_{0}^{\infty}e^{-rt-bt^c}\,dt=m_{eq}\pm aH_{1,1}^{1,1}\left[\frac{b}{r^c}\left|\begin{array}{cc}
        (0,c)  \\
         (0,1) 
    \end{array}\right.\right],
\end{align}
where we use relations~(\ref{Hexp}) and (\ref{Laplace H}). 

\subsection{At critical point $T=T_c$}\label{appB3}

At critical point, the magnetization is given by
\begin{align}
    m(t)\approx b_c t^{-\phi}, 
\end{align}
where $\phi=\frac{\beta}{\nu z}$, $\nu$ and $\beta$ are respectively the correlation length and the order parameter critical exponents, while $z$ is the dynamical critical exponent.

The magnetization density then becomes
\begin{align}
     \hat{P}_r(m,s)&=\frac{(s+r)^\alpha}{(s+r)^\alpha-r^\alpha}\int_{0}^{\infty}e^{-st}\frac{\Gamma(\alpha,rt)}{\Gamma(\alpha)}\delta\left(m-b_c t^{-\phi}\right)dt\nonumber\\&=\frac{(s+r)^\alpha}{(s+r)^\alpha-r^\alpha}\frac{[b_c/m]^{1/\phi}}{\Gamma(\alpha)\phi m}\exp\left(-s[b_c/m]^{1/\phi}\right)\Gamma\left(\alpha,r[b_c/m]^{1/\phi}\right),
\end{align}
which by inverse Laplace transform has the form
\begin{align}
    P_{r}(m,t)=\frac{[b_c/m]^{1/\phi}}{\Gamma(\alpha)\phi m}\Gamma\left(\alpha,r[b_c/m]^{1/\phi}\right)\left[\delta\left(t-T(m)\right)+r^\alpha e^{-r\left[t-T(m)\right]}(t-T(m))^{\alpha-1}E_{\alpha,\alpha}\left(r^\alpha[t-T(m)]^\alpha\right)\right],
\end{align}
where $T(m)=[b_c/m]^{1/\phi}$. In the long time limit, we find the stationary magnetization density,
\begin{align}
    P_r^{st}(m)&=\frac{r}{\alpha}\int_{0}^{\infty}\frac{\Gamma(\alpha,rt)}{\Gamma(\alpha)}\delta\left(m-b_c t^{-\phi}\right)dt=\frac{r[b_c/m]^{1/\phi}}{\Gamma(1+\alpha)\,\phi\, m}\Gamma\left(\alpha,r\left[b_c/m\right]^{1/\phi}\right).\label{pst-ness-critical_app}
\end{align}

For the mean magnetization, we find
\begin{align}
    \langle \hat{m}(s) \rangle_r=\frac{(s+r)^\alpha}{(s+r)^\alpha-r^\alpha}\int_{0}^{\infty}e^{-st}\frac{\Gamma(\alpha,rt)}{\Gamma(\alpha)}b_ct^{-\phi}\,dt=\frac{b_c}{\Gamma(\alpha)} \frac{(s+r)^\alpha}{(s+r)^\alpha-r^\alpha}\,\mathcal{L}\left[\Gamma(\alpha,rt)t^{-\phi}\right].
\end{align}
The inverse Laplace transform yields
\begin{align}
    \langle m(t) \rangle_r&=\frac{b_c}{\Gamma(\alpha)}\left[\Gamma(\alpha,rt)t^{-\phi}+r^\alpha\int_{0}^{t}  e^{-r(t-t')}(t-t')^{\alpha-1}E_{\alpha,\alpha}\left(r^\alpha(t-t')^\alpha\right)\Gamma(\alpha,rt')t'^{-\phi}dt'\right].
\end{align}
In the long time limit it saturates to
\begin{align}
    \langle m \rangle_r=\frac{r}{\alpha}\int_{0}^{\infty}\frac{\Gamma(\alpha,rt)}{\Gamma(\alpha)}b_ct^{-\phi}\,dt=\frac{b_cr^{\phi}}{1-\phi}\frac{\Gamma(1+\alpha-\phi)}{\Gamma(1+\alpha)}.
\end{align}

For $\alpha=1$, we recover the known results for exponential resetting, see Ref.~\cite{magoni2020ising},
\begin{align}
    P_r^{st}(m)=\frac{r[b_c/m]^{1/\phi}}{\phi\, m}\exp\left(-r\left[b_c/m\right]^{1/\phi}\right),
\end{align}
\begin{align}
    \langle m \rangle_r=b_cr^{\phi}\Gamma(1-\phi).
\end{align}

\subsection{Monte Carlo simulations}\label{appB4}

\begin{itemize}
    \item \textbf{Paramagnetic domain $T>T_c$:} To generate Fig.~\ref{fig-ness-2d}(a), first we simulated the underlying dynamics of 2D Ising model by considering $256\times 256$ spins with $T=3.5>T_c$ starting from initial magnetization $m_0=0.9$. Since the long-time behavior of the magnetization decays exponentially \textit{i.e.} $m(t)\sim a_1 e^{-\lambda_1 t}$, by performing data fitting, we found $\lambda_1\simeq 0.1169$ and $a_1=0.8419$. Further, incorporating these estimated constants in Eq.~\eqref{pst-ness-para}, we analyzed the stationary state as indicated in Fig.~\ref{fig-ness-2d} (indicated with the blue curve).
    
    \item \textbf{Ferromagnetic domain $T<T_c$:} Here, we have simulated 2D Ising model with $T=2.05<T_c$ over $256\times 256$ lattice size without resetting, for which the equilibrium magnetization $m_{eq}=0.8927$. Starting with the initial configuration $m_0=0.99$, the fitted relaxation curve to the stretched-exponential form $m(t)\simeq m_{eq}+ae^{-bt^c}$ and obtained $a=0.0966,~b=0.432$ and $c=0.591$. Using these constants with $r=0.2$ in Eq.~\eqref{pst-ness-ferro}, we got the resetting-mediated stationary state as illustrated in Fig.~\ref{fig-ness-2d} (indicated with the green curve).

    \item \textbf{Critical domain $T=T_c$:} At critical temperature $T=T_c=2.269$, we got $b_c=0.9595$ and $\phi=0.05824$ by performing the simulation for 2D Ising model without resetting. Finally, keeping a fixed resetting rate $r=0.2$ and $\alpha=20$, we got a good agreement between the theoretical (see Eq.~\eqref{pst-ness-critical}) and numerical results as described in Fig.~\ref{fig-ness-2d} (described with red color). 
\end{itemize}

\section{Mittag-Leffler functions and Fox $H$-function}\label{appC}

The three-parameter M-L function (also known as the Prabhakar function) is defined by \cite{prabhakar1971singular}
\begin{equation}\label{three parameter ML}
E_{\alpha,\beta}^\gamma(z)=\sum_{k=0}^{\infty}\frac{(\gamma)_k}{\Gamma(\alpha k+\beta)}\frac{z^k}{k!},
\end{equation}
where $\beta, \gamma, z \in \mathbb{C}$, $\Re(\alpha)>0$, $(\gamma)_{k}$ is the Pochhammer symbol, $    (\gamma)_{0}=1$, $(\gamma)_{k}=\frac{\Gamma(\gamma+k)}{\Gamma(\gamma)}$. It is a generalization of the two-parameter M-L function, $E_{\alpha,\beta}^{1}(z)=E_{\alpha,\beta}(z)$,
\begin{equation}\label{two parameter ML}
 E_{\alpha,\beta}(z)=\sum_{k=0}^{\infty}\frac{z^k}{\Gamma(\alpha k+\beta)},
\end{equation}
and one parameter M-L function, $E_{\alpha,1}^{1}(z)=E_{\alpha,1}(z)=E_{\alpha}(z)$,
\begin{equation}\label{one parameter ML}
 E_{\alpha}(z)=\sum_{k=0}^{\infty}\frac{z^k}{\Gamma(\alpha k+1)}.
\end{equation}
For $0<\alpha<2$ one obtains the following asymptotic \cite{gorenflo2020mittag,garra2018prabhakar}
\begin{align}\label{ml_asumpt_plus}
    E_{\alpha,\beta}^{\gamma}(z)=\frac{1}{\alpha^{\gamma}\Gamma(\gamma)}z^{(\gamma-\beta)/\alpha}e^{z^{1/\alpha}}, \quad z\rightarrow\infty. 
\end{align}
Moreover, for $0<\alpha<2$, by means of the expression, see for example \cite{gorenflo2020mittag,garra2018prabhakar},
\begin{equation}\label{GML_formula3}
E_{\alpha,\beta}^{\gamma}(-z)=\frac{z^{-\gamma}}{\Gamma(\gamma)}\sum_{n=0}^{\infty}\frac{\Gamma(\gamma+n)}{\Gamma(\beta-\alpha(\gamma+n))}\frac{(-z)^{-n}}{n!}, \quad z>1,
\end{equation}
one finds the asymptotic behavior of the three-parameter M-L function. For large $z$ ($z\gg1$) one finds
\begin{equation}\label{GML large z}
E_{\alpha,\beta}^{\gamma}(-z)\sim\frac{z^{-\gamma}}{\Gamma(\beta-\alpha\gamma)}-\gamma\frac{z^{-(\gamma+1)}}{\Gamma(\beta-\alpha(\gamma+1))}, \quad z\gg1.
\end{equation}
In the opposite case of $z\ll1$, the three parameter M-L function behaves as  ($z=\lambda t^\alpha$)
\begin{align}\label{GML small z alpha}
E_{\alpha,\beta}^{\gamma}(\pm\lambda t^{\alpha})\sim\frac{1}{\Gamma(\beta)}\pm\gamma\frac{\lambda t^{\alpha}}{\Gamma(\alpha+\beta)}\sim\frac{1}{\Gamma(\gamma)}\exp\left(\pm\gamma\frac{\Gamma(\beta)}{\Gamma(\alpha+\beta)}\lambda t^{\alpha}\right), \quad t\ll1.
\end{align}
For $0<\alpha<1$ it is a stretched exponential, while for $1<\alpha<2$ it is a compressed exponential. 

The Laplace transform of the three parameter M-L function reads
\begin{equation}\label{Laplace ML3_1}
\mathcal{L}\left[t^{\beta-1}E_{\alpha, \beta}^{\gamma}\left(\pm\lambda t^{\alpha}\right)\right]=\frac{s^{\alpha\gamma-\beta}}{(s^\alpha\mp\lambda)^\gamma},
\end{equation}
where $|\lambda/s^{\alpha}|<1$.

The Fox $H$-function is defined by means of the following Mellin-Barnes integral~\cite{mathai2008special,mathai2009h}
\begin{align}\label{H_integral}
H_{p,q}^{m,n}(z)=H_{p,q}^{m,n}\left[z\left|\begin{array}{c c}
    (a_1,A_1),...,(a_p,A_p)\\
    (b_1,B_1),...,(b_q,B_q)
  \end{array}\right.\right]=H_{p,q}^{m,n}\left[z\left|\begin{array}{c l}
    (a_p,A_p)\\
    (b_q,B_q)
  \end{array}\right.\right]=\frac{1}{2\pi\imath}\int_{\Omega}\theta(s)z^{-s}\,ds,
\end{align}
where
\begin{align}\label{theta_H}
    \theta(s)=\frac{\prod_{j=1}^{m}\Gamma(b_j+B_js)\prod_{j=1}^{n}
    \Gamma(1-a_j-A_js)}{\prod_{j=m+1}^{q}\Gamma(1-b_j-B_js)\prod_{j=n+1}^{p}\Gamma(a_j+A_js)},
\end{align}
$0\leq n\leq p$, $1\leq m\leq q$, $a_i,b_j \in \mathrm{C}$, $A_i,B_j\in\mathrm{R}^{+}$, $i=1,...,p$, $j=1,...,q$. Contour integration $\Omega$ starts at $c-\imath\infty$ and finishes at $c+\imath\infty$ separating the poles of the function $\Gamma(b_j+B_js)$, $j=1,...,m$ with those of the function $\Gamma(1-a_i-A_is)$, $i=1,...,n$.

The exponential function is a special case of the Fox $H$-function~\cite{mathai2008special,mathai2009h}
\begin{align}\label{Hexp}
H_{0,1}^{1,0}\left[z\left|\begin{array}{cc}
\\
(0,1)\end{array}\right.\right]=e^{-z}.
\end{align}

The Laplace transformation formula for the Fox $H$-function is given by~\cite{mathai2008special,mathai2009h}
\begin{align}\label{Laplace H}
\mathcal{L}\left[t^{\rho-1}H_{p,q}^{m,n}\left[zt^{\sigma}\left|\begin{array}{c
l}
    (a_p,A_p)\\
    (b_q,B_q)
  \end{array}\right.\right]\right]
  =s^{-\rho}H_{p+1,q}^{m,n+1}\left[zs^{-\sigma}\left|\begin{array}{c
l}
(1-\rho,\sigma),(a_p,A_p)\\
    (b_q,B_q)
  \end{array}\right.\right].
\end{align}

\end{appendix}

\twocolumngrid
\bibliography{reference}


\end{document}